\documentclass[twocolumn,notitlepage,prb,superscriptaddress,longtable, longbibliography]{revtex4-2}
\usepackage[version=4]{mhchem} 
\usepackage{amsthm}
\usepackage{amsmath}
\usepackage{amssymb}
\usepackage{mathdots}
\usepackage{graphicx}
\usepackage{mathrsfs}
\usepackage{longtable}
\usepackage{dcolumn}
\usepackage{booktabs}
\usepackage{multirow}
\usepackage{physics}
\makeatletter

\@ifundefined{textcolor}{}
{%
 \definecolor{BLACK}{gray}{0}
 \definecolor{WHITE}{gray}{1}
 \definecolor{RED}{rgb}{1,0,0}
 \definecolor{GREEN}{rgb}{0,1,0}
 \definecolor{BLUE}{rgb}{0,0,1}
 \definecolor{CYAN}{cmyk}{1,0,0,0}
 \definecolor{MAGENTA}{cmyk}{0,1,0,0}
 \definecolor{YELLOW}{cmyk}{0,0,1,0}
}

\usepackage{braket}
\usepackage[backref=true,
bookmarksnumbered=true,
bookmarks=true,
bookmarksopen=true,
colorlinks=true,
citecolor=blue,
linkcolor=blue,
anchorcolor=green,
urlcolor=blue,unicode=false]{hyperref}

\begin{document}
\title{Probing strong and almost strong zero modes from boundary measurements}
\author{Ilyoun Na}
    \email{ilyoun1214@berkeley.edu}
    \affiliation{Department of Physics, University of California, Berkeley, California 94720, USA}
    \affiliation{Materials Sciences Division, Lawrence Berkeley National Laboratory, Berkeley, California 94720, USA}
    \affiliation{Molecular Foundry, Lawrence Berkeley National Laboratory, Berkeley, California 94720, USA}
\author{Jack Kemp}
    \affiliation{Cavendish Laboratory, University of Cambridge, Cambridge, CB3 0HE, UK}
\author{Sin\'{e}ad M. Griffin}
    \email{sgriffin@lbl.gov}
    \affiliation{Materials Sciences Division, Lawrence Berkeley National Laboratory, Berkeley, California 94720, USA}
    \affiliation{Molecular Foundry, Lawrence Berkeley National Laboratory, Berkeley, California 94720, USA}
\author{Yang Peng}
    \email{yang.peng@csun.edu}
    \affiliation{Department of Physics and Astronomy, California State University, Northridge, Northridge, California 91330, USA}
    \affiliation{Institute of Quantum Information and Matter and Department of Physics, California Institute of Technology, Pasadena, California 91125, USA}
\date{\today}

\begin{abstract}
Strong and almost strong zero modes can produce long-lived boundary correlations, but a single local observable cannot generally distinguish independent slow contributions that share a symmetry charge. We develop a diagnostic to identify multiple long-lived boundary observables using a small set of local measurements. For a spin-$1/2$ chain, we begin with the $15$ traceless Pauli operators on the first two sites, organize them by charge under a known symmetry, and select candidate probes by minimizing the second Liouvillian moment, the squared norm of their commutator with the Hamiltonian. We then analyze their full infinite-temperature correlation matrix to resolve independent long-lived contributions over a finite observation window. In a dimerized $ZXZ$ chain, a nearest-neighbor $ZZ$ perturbation breaks the two sublattice spin-flip symmetries while preserving their product. Using the remaining global symmetry, we identify two distinct long-lived boundary observables in the odd sector and an additional long-lived observable in the even sector. These results are stable when the set of candidate probes is enlarged. Our diagnostic identifies local measurements sensitive to multiple components of the boundary dynamics without assuming their dressed operator forms.
\end{abstract}

\maketitle
\section{Introduction}
\label{sec:intro}
Strong zero modes (SZMs) are quasilocal boundary operators that commute with the Hamiltonian up to corrections exponentially small in system size and transform nontrivially under a global symmetry~\cite{Kitaev2001,Fendley2012,Fendley2016,Alicea2016,Vernier2024}. For a $\mathbb{Z}_2$ symmetry, an SZM that anticommutes with the symmetry generator and squares to the identity implies approximate pairing of eigenstates with opposite symmetry charges throughout the many-body spectrum. Consequently, local boundary observables with appreciable overlap with an SZM can retain long-lived correlations even at infinite temperature. Exact SZMs were long associated with free-fermion or integrable models, but they have recently been constructed in nonintegrable Hamiltonians as well~\cite{Moudgalya2026}. More generically, integrability-breaking perturbations convert an SZM into an almost strong zero mode (ASZM), whose boundary correlations remain long-lived over a prethermal window but ultimately decay~\cite{Kemp2017,Else2017,Yates2019,Yates2020,Yates2020_2,Yates2021,Yeh2023,Olund2025}. Multiple long-lived boundary operators may also coexist and support a coherent boundary qubit, as demonstrated in interacting spin chains~\cite{Kemp2020}. These phenomena are now accessible on programmable quantum hardware. Majorana edge modes and their prethermal resilience have been observed on a chain of superconducting qubits, where the late-time decay of multiqubit Pauli operators was used to reconstruct the edge-mode profile~\cite{Mi2022}, and prethermal SZMs in a dimerized cluster chain of $100$ superconducting qubits have been used as logical qubits~\cite{Jin2025}.

Identifying such modes in a generic Hamiltonian remains challenging. Existing approaches often rely on explicit analytical constructions~\cite{Fendley2016}, mappings to effective models~\cite{Kemp2020}, or a systematic analysis of the symmetry and conserved-operator structure of the Hamiltonian~\cite{Moudgalya2026}. Slowly relaxing operators of finite support can also be found numerically by minimizing the norm of their commutator with the Hamiltonian~\cite{Kim2015,Lin2017,Pancotti2018}, and Krylov edge spectroscopy applies this minimization to symmetry-resolved boundary operators to recover the edge operators of symmetry-protected topological phases~\cite{Menzler2026}. From the experimental side, only a limited set of local observables is accessible, and the operators that best overlap with the dressed modes are generally not known in advance. The problem becomes particularly acute when several long-lived modes share the same symmetry charge. In this case, symmetry resolution alone cannot distinguish them, while a single boundary autocorrelation generally contains overlapping weight from different modes. This motivates a practical question. Can a small set of local boundary measurements reveal how many independent long-lived observables are accessible and identify the operators that best probe them?

\begin{figure*}[t]
    \centering
    \includegraphics[width=\textwidth]{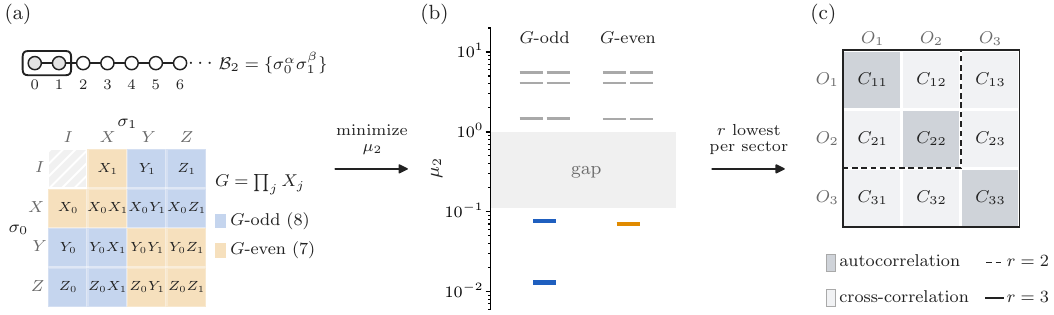}
    \caption{Overview of the boundary diagnostic. (a) The probe space $\mathcal{B}_2$ consists of the $15$ traceless Pauli operators on the first two sites of an open chain. Under the global spin flip $G=\prod_j X_j$, it separates into $8$ odd and $7$ even operators. (b) Spectrum of the second Liouvillian moment $\mu_2$ in each sector, in units of $\lambda_1^2$, for the Hamiltonian in Eq.~\eqref{eq:H} with the parameters of Fig.~\ref{fig:present}. Nearly degenerate levels are drawn side by side. Two odd operators and one even operator (colored) lie below the gap. (c) The $r$ operators with the smallest $\mu_2$ in a given sector define the correlation matrix $C_{\alpha\beta}(t)$, whose diagonal and off-diagonal entries are the autocorrelations and cross-correlations of the probes. The probe space for $r=2$ (dashed) is nested in that for $r=3$ (solid).}
    \label{fig:schematic}
\end{figure*}

In this work, we develop a boundary diagnostic based on a small space of experimentally accessible Hermitian operators, summarized in Fig.~\ref{fig:schematic}. For a spin-$1/2$ chain, we consider the complete set of $15$ traceless Pauli operators supported on the first two sites and identify linear combinations that minimize the second Liouvillian moment, $\mu_2=\left\|[H,O]\right\|^2/\left\|O\right\|^2$. Two sites already contain the leading terms of the boundary modes studied here, and larger boundary regions capture more of a quasilocal mode at the cost of less local measurements. When a symmetry operation is known, the search can be organized into its symmetry-charge sectors without requiring knowledge of the full symmetry group. A small second moment alone neither establishes long-lived dynamics nor determines how many independent slow observables a sector contains. We therefore examine the full infinite-temperature correlation matrix of the selected operators, $C_{\alpha\beta}(t)=\mathrm{Tr}[O_\alpha^\dagger O_\beta(t)]/\mathrm{Tr}\,\mathbb{I}$, and this second step is the central element of our approach. The long-time plateaus of the eigenvalues of its symmetric part count the independent long-lived observables, the corresponding eigenvectors identify the measurements that probe each of them, and enlarging the candidate operator space tests the stability of the count.

We demonstrate our approach in the dimerized $ZXZ$ cluster chain~\cite{Kemp2020}, a model of the type recently realized on a superconducting processor~\cite{Jin2025}, supplemented by a nearest-neighbor $ZZ$ perturbation. In the absence of this perturbation, the three local boundary observables $X_0Z_1$, $Z_0$, and $Y_0Z_1$, which form the leading terms of dressed strong or almost strong zero modes, carry distinct charges under the sublattice $\mathbb{Z}_2\times\mathbb{Z}_2$ symmetries. The $ZZ$ perturbation breaks these symmetries individually while preserving their product, leaving a single global $\mathbb{Z}_2$ symmetry. Consequently, $X_0Z_1$ and $Z_0$ share the same odd symmetry charge, whereas $Y_0Z_1$ belongs to the even sector. Without assuming these boundary operators in advance, our diagnostic identifies two independent long-lived observables within the odd sector, together with an additional long-lived observable in the even sector. The even observable outlives the odd ones, consistent with a second-order perturbative obstruction that affects only the odd operators. These results demonstrate that local boundary measurements can resolve multiple long-lived boundary modes even when the remaining symmetry alone cannot distinguish them.

\section{Selection of boundary probes}
\label{sec:diagnostic}
We consider a spin-$1/2$ chain with open boundary conditions described by a local Hamiltonian $H$ and construct a set of Hermitian operators supported near its boundary. Our objective is to identify local observables with small commutators with the Hamiltonian, which serve as candidate probes of long-lived boundary dynamics. This construction does not require prior knowledge of the explicit forms of strong or almost strong zero modes.

For concreteness, we consider the complete set of $15$ traceless Pauli operators supported on the first two sites [see Fig.~\ref{fig:schematic}(a)],
\begin{equation}
\mathcal{B}_2=\left\{\sigma_0^\alpha\sigma_1^\beta\,\middle|\,\alpha,\beta\in\{0,x,y,z\},\;(\alpha,\beta)\neq(0,0)\right\},
\label{eq:basis}
\end{equation}
where $\sigma^0=\mathbb{I}$ and $\sigma^{x,y,z}=X,Y,Z$. The operators $P_a\in\mathcal{B}_2$ are orthonormal under the infinite-temperature Hilbert--Schmidt inner product
\begin{equation}
(A|B)=\frac{\mathrm{Tr}(A^\dagger B)}{\mathrm{Tr}\,\mathbb{I}},
\label{eq:inner}
\end{equation}
with the corresponding norm $\|A\|^2=(A|A)$. An arbitrary Hermitian observable in this space can be expressed as
\begin{equation}
O(\boldsymbol{v})=\sum_{a=1}^{15}v_aP_a,\qquad v_a\in\mathbb{R}.
\label{eq:expand}
\end{equation}

For each such observable we define the second Liouvillian moment
\begin{equation}
\mu_2(O)=\frac{\|[H,O]\|^2}{\|O\|^2}
=\frac{\boldsymbol{v}^{\mathsf{T}}K\boldsymbol{v}}{\boldsymbol{v}^{\mathsf{T}}M\boldsymbol{v}},
\label{eq:mu2}
\end{equation}
where
\begin{equation}
K_{ab}=\big([H,P_a]\,\big|\,[H,P_b]\big),\qquad M_{ab}=(P_a|P_b).
\label{eq:KM}
\end{equation}
%
The second moment sets the short-time decay of the normalized autocorrelation of $O(t)=e^{iHt}Oe^{-iHt}$, $(O|O(t))/(O|O)=1-\mu_2t^2/2+O(t^4)$, so we refer to operators with small $\mu_2$ as low-leakage operators. Since each $[H,P_a]$ is anti-Hermitian, $K$ is a real, symmetric, and positive semidefinite matrix. For a local Hamiltonian, it involves only the terms of $H$ that overlap the two boundary sites and is independent of the system size. Minimizing $\mu_2$ in Eq.~\eqref{eq:mu2} over $\boldsymbol{v}$ gives the generalized eigenvalue problem
\begin{equation}
K\boldsymbol{v}_n
=\mu_{2,n}M\boldsymbol{v}_n.
\label{eq:generalized_eigenproblem}
\end{equation}
%
For the Pauli basis, $M$ is the identity. We retain it because a symmetry-projected basis need not be orthonormal. The eigenvectors with the smallest eigenvalues define orthonormal Hermitian operators with the smallest second moments in the chosen boundary space. The same minimization has been used to construct slowly relaxing operators of finite support~\cite{Kim2015,Lin2017,Pancotti2018} and to recover edge operators of symmetry-protected topological phases~\cite{Menzler2026}. The second moment $\mu_2(O)$ coincides with $b_1^2$, the square of the first Lanczos coefficient generated by $O$ under the Liouvillian $\mathcal{L}=[H,\,\cdot\,]$~\cite{Parker2019}, which connects the selection step to the Krylov description discussed in Sec.~\ref{sec:conclusion}.

When a symmetry operation $G$ of the Hamiltonian is known, with $[H,G]=0$ and $G^2=\mathbb{I}$, the operator space decomposes into sectors of definite charge under the adjoint action of $G$. Any operator can be projected onto charge $q=\pm1$ as $O^{(q)}=\tfrac{1}{2}(O+qGOG^{-1})$, which satisfies $GO^{(q)}G^{-1}=qO^{(q)}$. Because the Liouvillian preserves these symmetry sectors, the minimization can be performed independently within each sector. This requires only the chosen symmetry operation and does not rely on knowledge of the complete symmetry group. For a symmetry that is itself a product of single-site Pauli operators, such as the global spin flip considered below, every $P_a$ already carries a definite charge. The projection then simply partitions $\mathcal{B}_2$ into an odd sector of $8$ operators and an even sector of $7$, as shown in Fig.~\ref{fig:schematic}(a), and $K$ has no matrix elements connecting the two sectors.

Within each symmetry sector, we select the $r$ eigenoperators with the smallest $\mu_2$ as candidate boundary probes. A gap in the $\mu_2$ spectrum guides this selection. Figure~\ref{fig:schematic}(b) shows the sector-resolved spectra for the dimerized $ZXZ$ chain studied below, where two odd operators and one even operator are separated from the remaining ones by more than an order of magnitude. A small $\mu_2$ constrains only the short-time decay, and $r$ need not equal the number of independent long-lived observables. We therefore examine the full correlation matrix of these probes and vary $r$, as discussed in the following section.

\section{Correlation-matrix analysis}
\label{sec:corrmat}
Several boundary modes may overlap with the same low-leakage probes and carry identical symmetry charges. To separate their dynamical contributions, we examine the full correlation matrix of the probes rather than each autocorrelation separately.

\begin{figure*}[t]
    \centering
    \includegraphics[width=\textwidth]{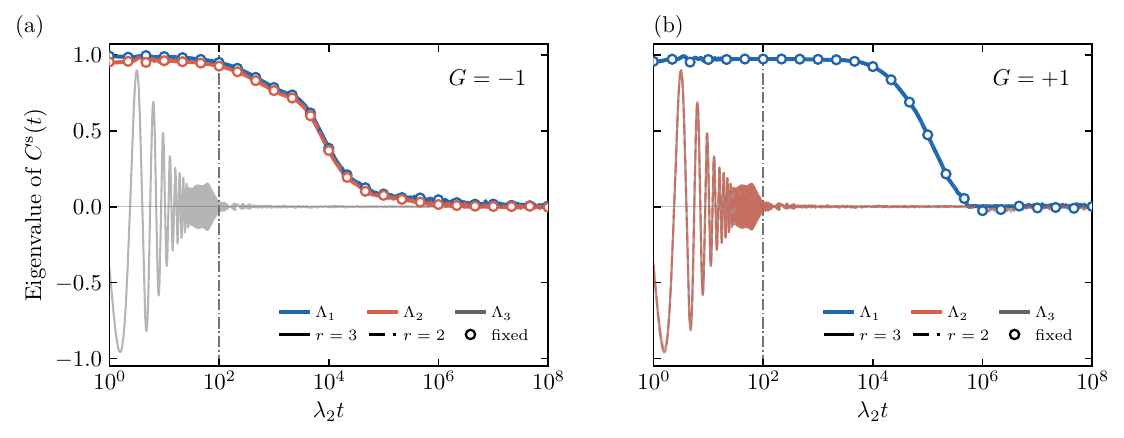}
    \caption{Correlation-matrix diagnosis of long-lived boundary observables in the dimerized $ZXZ$ chain with a symmetry-breaking $ZZ$ perturbation. Eigenvalues $\Lambda_j(t)$ of the symmetrized infinite-temperature correlation matrix $C^{\mathrm{s}}(t)$ in the (a) odd ($G=-1$) and (b) even ($G=+1$) symmetry sectors. Colors distinguish eigenvalue indices, while solid and dashed lines correspond to the $r=3$ and $r=2$ lowest-leakage boundary probes, respectively. Two eigenvalues remain long-lived in the odd sector, whereas only one persists in the even sector, and the remaining eigenvalues decay by $\lambda_2 t\sim10^{2}$. Open circles represent the eigenvalues of $\widetilde C^{[t_0]}(t)$ in Eq.~\eqref{eq:characterization}, obtained by projecting onto the fixed subspace spanned by the $m$ leading eigenvectors of $C^{\mathrm{s}}(t_0)$, with $m=2$ in (a) and $m=1$ in (b). The vertical dash-dotted line marks the reference time $\lambda_2 t_0=10^2$. The long-lived eigenvalues for $r=2$ and $r=3$ and those of the fixed subspace coincide exactly by the $\mathcal T$ symmetry (see Sec.~\ref{sec:model}). The parameters of the Hamiltonian in Eq.~\eqref{eq:H} are $L=14$, $\lambda_1=1$, $\lambda_2=0.6$, $\Gamma=\Gamma_2=0.05$, and $\mu=0.1$.}
    \label{fig:present}
\end{figure*}

For $r$ selected operators $\{O_\alpha\}_{\alpha=1}^{r}$, we define the infinite-temperature correlation matrix
\begin{equation}
C_{\alpha\beta}(t)=(O_\alpha|O_\beta(t))
=\frac{\mathrm{Tr}[O_\alpha^\dagger O_\beta(t)]}{\mathrm{Tr}\,\mathbb{I}}.
\label{eq:corrmat}
\end{equation}
By construction, $C_{\alpha\beta}(0)=\delta_{\alpha\beta}$. The diagonal elements describe the autocorrelations of individual probes, while the off-diagonal elements capture their dynamical cross-correlations, as sketched in Fig.~\ref{fig:schematic}(c). The infinite-time average of such a matrix has been used to count the conserved quantities of integrable and disordered chains from its nonvanishing eigenvalues~\cite{Mierzejewski2015,Mierzejewski2018}, and here we apply the idea to boundary operators at finite times.

To illustrate the role of these cross-correlations, consider a set of approximately conserved, orthonormal Hermitian boundary operators $\{\Psi_j\}_{j=1}^{m}$. When their slow dynamics can be approximately separated from rapidly relaxing contributions, the correlation matrix takes the schematic form
\begin{equation}
C_{\alpha\beta}(t)\simeq
\sum_{j,k}w_{\alpha j}F_{jk}(t)w^*_{\beta k}
+C^{\mathrm{fast}}_{\alpha\beta}(t),
\label{eq:schematic}
\end{equation}
where $w_{\alpha j}=(O_\alpha|\Psi_j)$ measures the weight of a long-lived operator on a local probe, and $F_{jk}(t)=(\Psi_j|\Psi_k(t))$ describes the dynamics within the slow subspace. Since the probes and the operators $\Psi_j$ are Hermitian, both $w_{\alpha j}$ and $F_{jk}(t)$ are real. An individual autocorrelation generally combines contributions from several long-lived operators, whereas the full matrix retains information about their distinct projections onto the selected probe space. 
In particular, the rank of the overlap matrix $W=(w_{\alpha j})$ gives the number of linearly independent projected slow operators, which may be smaller than the number of long-lived operators in the full system. 
The rank of the slow contribution to the correlation matrix cannot exceed $\operatorname{rank}W$, although it need not saturate this bound at a given time. Thus, the full matrix can resolve independent long-lived operators even within a single symmetry-charge sector, provided their projections onto the probe space are sufficiently distinct. This decomposition only motivates the analysis, since our diagnostic requires neither explicit knowledge of the operators $\Psi_j$ nor their overlaps $w_{\alpha j}$.

For Hermitian boundary probes, the correlation matrix is real and satisfies
\begin{equation}
C_{\alpha\beta}(t)=C_{\beta\alpha}(-t).
\label{eq:transpose}
\end{equation}
By contrast, at fixed times, it is generally nonsymmetric, and so may possess complex eigenvalues. To characterize the autocorrelations of Hermitian combinations of the selected probes, we introduce its symmetric part, $C^{\mathrm{s}}(t)=\tfrac{1}{2}[C(t)+C(t)^{\mathsf T}]$. For an arbitrary normalized Hermitian combination $O_{\boldsymbol u}=\sum_\alpha u_\alpha O_\alpha$, with real coefficients satisfying $\boldsymbol u^{\mathsf T}\boldsymbol u=1$, we have
\begin{equation}
(O_{\boldsymbol u}|O_{\boldsymbol u}(t))
=\boldsymbol u^{\mathsf T}C^{\mathrm{s}}(t)\boldsymbol u,
\label{eq:rayleigh}
\end{equation}
since the antisymmetric part of $C(t)$ drops out of the quadratic form. By the Cauchy--Schwarz inequality, this autocorrelation is bounded by unity in magnitude, so all eigenvalues of $C^{\mathrm{s}}(t)$ lie in $[-1,1]$. By the Rayleigh--Ritz variational principle, the eigenvectors of $C^{\mathrm{s}}(t)$ identify the Hermitian combinations that extremize the autocorrelation at a given time. The largest eigenvalue gives the maximum autocorrelation within the selected operator space, while successive eigenvalues characterize the corresponding extrema under orthogonality constraints.

We denote the eigenvalues of $C^{\mathrm{s}}(t)$ by $\Lambda_1(t)\geq\cdots\geq\Lambda_r(t)$ and the corresponding orthonormal eigenvectors by $\boldsymbol u_j(t)$. After the initial relaxation, several persistent positive eigenvalues indicate that distinct Hermitian combinations retain substantial autocorrelation over the observation window. Since the eigenvectors $\boldsymbol u_j(t)$ may vary with time, such persistence does not by itself imply that the same fixed observables remain long-lived.

To test this, we choose a reference time $t_0$ within the long-lived regime and take the eigenvectors $\boldsymbol u_j(t_0)$, $j=1,\ldots,m$, associated with the $m$ leading eigenvalues of $C^{\mathrm{s}}(t_0)$. They define fixed Hermitian operators $\widetilde O_j^{[t_0]}=\sum_\alpha [\boldsymbol u_j(t_0)]_\alpha O_\alpha$, whose symmetrized correlations form the $m\times m$ matrix
\begin{equation}
\widetilde C^{[t_0]}_{jk}(t)
=\boldsymbol{u}_j(t_0)^{\mathsf T}
C^{\mathrm{s}}(t)\,
\boldsymbol{u}_k(t_0).
\label{eq:characterization}
\end{equation}
Its diagonal entries are the autocorrelations $(\widetilde O_j^{[t_0]}|\widetilde O_j^{[t_0]}(t))$ of the fixed operators, and it reduces to $\mathrm{diag}[\Lambda_1(t_0),\ldots,\Lambda_m(t_0)]$ at $t=t_0$. Its eigenvalues measure the autocorrelation retained within the $m$-dimensional subspace fixed at $t_0$, irrespective of how the instantaneous eigenvectors rotate inside it, which makes the test insensitive to near degeneracies among the leading eigenvalues. By the Poincar\'e separation theorem, each eigenvalue of $\widetilde C^{[t_0]}(t)$ is bounded above by the corresponding eigenvalue of $C^{\mathrm{s}}(t)$, with equality when the leading eigenspace of $C^{\mathrm{s}}(t)$ coincides with the subspace fixed at $t_0$. The difference between the two therefore quantifies how much the slow subspace drifts over the observation window. Persistence of the eigenvalues of $\widetilde C^{[t_0]}(t)$ provides evidence for $m$ independent long-lived Hermitian observables. 

Finally, we test the convergence of the diagnostic by increasing the number $r$ of selected operators. Since the selected probe spaces are nested, $C^{\mathrm{s}}_r(t)$ is a principal submatrix of $C^{\mathrm{s}}_{r+1}(t)$ [see Fig.~\ref{fig:schematic}(c)], and their eigenvalues obey the interlacing inequalities
\begin{equation}
\Lambda_j^{(r+1)}(t)
\geq \Lambda_j^{(r)}(t)
\geq \Lambda_{j+1}^{(r+1)}(t).
\label{eq:interlacing}
\end{equation}
Enlarging the probe space therefore cannot decrease the leading eigenvalues at a fixed time. Convergence is assessed by whether the leading persistent eigenvalues saturate and whether additional long-lived observables emerge. If further symmetries make $C^{\mathrm{s}}(t)$ block diagonal, the comparison is informative only within a block, as we show for the present model in Sec.~\ref{sec:model}. Together with the fixed-subspace test, this distinguishes the number of selected probes from the number of independent long-lived boundary observables accessible to the measurements.
%
\section{Dimerized $ZXZ$ chain with reduced symmetry}
\label{sec:model}
We apply our diagnostic to a dimerized $ZXZ$ cluster chain with open boundary conditions, supplemented by a nearest-neighbor $ZZ$ coupling that reduces its protecting symmetry. For a chain of $L=2M$ sites labeled $j=0,\ldots,L-1$, the Hamiltonian is
\begin{equation}
\begin{aligned}
H={}&\lambda_1\sum_{j=0}^{M-2}Z_{2j}X_{2j+1}Z_{2j+2}
+\lambda_2\sum_{j=0}^{M-2}Z_{2j+1}X_{2j+2}Z_{2j+3}\\
&+\Gamma\sum_{j=0}^{L-1}X_j
+\Gamma_2\sum_{j=0}^{L-2}X_jX_{j+1}
+\mu\sum_{j=0}^{L-2}Z_jZ_{j+1}.
\end{aligned}
\label{eq:H}
\end{equation}
The alternating cluster couplings $\lambda_1$ and $\lambda_2$ introduce dimerization, while $\Gamma$ and $\Gamma_2$ describe transverse-field and nearest-neighbor $XX$ perturbations, respectively. Without the $ZZ$ coupling, the model was introduced with random couplings~\cite{Bahri2015}, and its dimerized, disorder-free version has been studied theoretically~\cite{Kemp2020} and on a superconducting processor~\cite{Jin2025}. The additional $ZZ$ coupling, controlled by $\mu$, modifies its symmetry structure. Among these terms, only the $XX$ coupling is not quadratic in Majorana fermions after a Jordan--Wigner transformation, so $\Gamma_2$ controls the interactions. 

In the absence of the $ZZ$ perturbation ($\mu=0$), the Hamiltonian preserves two independent sublattice spin-flip symmetries,
\begin{equation}
G_{\mathrm e}=\prod_{j\ \mathrm{even}}X_j,
\qquad
G_{\mathrm o}=\prod_{j\ \mathrm{odd}}X_j,
\label{eq:sublattice}
\end{equation}
which generate $\mathbb Z_2\times\mathbb Z_2$. The $ZZ$ perturbation breaks these symmetries individually, since each $Z_jZ_{j+1}$ changes sign under conjugation by either $G_{\mathrm e}$ or $G_{\mathrm o}$. Their product, however,
\begin{equation}
G=G_{\mathrm e}G_{\mathrm o}=\prod_{j=0}^{L-1}X_j,
\label{eq:G}
\end{equation}
remains conserved for arbitrary $\mu$. Thus, the sublattice $\mathbb Z_2\times\mathbb Z_2$ symmetry is reduced to a single global $\mathbb Z_2$ symmetry.

The consequences of this symmetry reduction are particularly transparent for the boundary degrees of freedom. In the unperturbed cluster limit $\Gamma=\Gamma_2=\mu=0$, the operators
\begin{equation}
\Sigma^x=X_0Z_1,\qquad
\Sigma^y=Y_0Z_1,\qquad
\Sigma^z=Z_0
\label{eq:Sigma}
\end{equation}
commute with the Hamiltonian and satisfy the Pauli algebra, forming an exact boundary qubit. At $\mu=0$ and for weak $\Gamma$ and $\Gamma_2$, these local operators are no longer conserved but remain the leading terms of dressed strong or almost strong zero modes~\cite{Kemp2020}.

Under the original sublattice symmetries, $\Sigma^x$, $\Sigma^y$, and $\Sigma^z$ carry charges $(+,-)$, $(-,-)$, and $(-,+)$ respectively, where the two signs denote their parities under $(G_{\mathrm e},G_{\mathrm o})$. They are therefore distinguished by the full $\mathbb Z_2\times\mathbb Z_2$ symmetry. Under the surviving global symmetry $G$, however, their charges become
\begin{equation}
G\Sigma^{x,z}G^{-1}=-\Sigma^{x,z},
\qquad
G\Sigma^yG^{-1}=+\Sigma^y.
\label{eq:Sigma_charge}
\end{equation}
Consequently, $\Sigma^x$ and $\Sigma^z$ belong to the same odd symmetry sector and can no longer be distinguished by their global symmetry charges alone. Whether both retain long-lived correlations in the presence of the $ZZ$ perturbation must instead be determined dynamically.

The origin of these boundary operators becomes transparent after a Jordan--Wigner transformation. In terms of the Majorana operators
\begin{equation}
a_j=\Big(\prod_{k<j}X_k\Big)Z_j,\qquad
b_j=\Big(\prod_{k<j}X_k\Big)Y_j,
\label{eq:JW}
\end{equation}
the Hamiltonian~\eqref{eq:H} reads
\begin{equation}
\begin{aligned}
H={}&i\lambda_1\sum_{j\ \mathrm{even}}b_ja_{j+2}
+i\lambda_2\sum_{j\ \mathrm{odd}}b_ja_{j+2}\\
&+i\sum_{j}b_j\left(\mu a_{j+1}-\Gamma a_j\right)
-\Gamma_2\sum_{j}a_jb_ja_{j+1}b_{j+1},
\end{aligned}
\label{eq:HMajorana}
\end{equation}
where each sum runs over all terms supported on the chain. The global symmetry $G$ is the fermion parity, and complex conjugation $\mathcal T=\mathcal K$ in the computational $Z$ basis leaves $a_j$ invariant and reverses the sign of $b_j$. For $\mu=\Gamma_2=0$, Eq.~\eqref{eq:HMajorana} describes two decoupled Kitaev chains~\cite{Kitaev2001,Kemp2020} on the even and odd sublattices, whose separate fermion parities are $G_{\mathrm e}$ and $G_{\mathrm o}$. Each chain contributes one Majorana zero mode at the left end, with leading terms $a_0=\Sigma^z$ and $a_1=\Sigma^x$, while $\Sigma^y=ia_1a_0$ is the parity of the boundary fermion formed by this pair. In this language, the $ZZ$ term is a single-particle tunneling between the two chains.

Equation~\eqref{eq:HMajorana} belongs to the family of time-reversal-symmetric Majorana chains analyzed in Ref.~\cite{Verresen2017}, with couplings of range zero, one, and two. Its quadratic part is characterized by an integer winding number $\omega$ that counts the Majorana zero modes at each end. For the couplings considered here, $\omega=2$ as long as $\mu^2<(\lambda_1-\Gamma)(\lambda_2-\Gamma)$, which holds for the parameters used below. The role of the $ZZ$ term is therefore not to remove the boundary modes but to remove the symmetries that label them. 

At $\mu=0$, the two Majorana modes carry different charges under the sublattice parities. At $\mu\neq0$, only $G$ and $\mathcal T$ remain. Both modes are odd under $G$ and even under $\mathcal T$, so no symmetry distinguishes them. They nevertheless cannot gap each other out, because the only local coupling between them, $ia_1a_0=\Sigma^y$, is odd under $\mathcal T$. Equivalently, the antiunitary symmetry $G\mathcal T$ reverses all three operators $\Sigma^{x,y,z}$ and squares to $-1$ on the boundary doublet, which is the protection mechanism identified for the cluster chain in Ref.~\cite{Verresen2017}. In the spin language, the unitary symmetry alone no longer protects the phase, since $H^2[\mathbb Z_2,U(1)]$ is trivial whereas $H^2[\mathbb Z_2\times\mathbb Z_2,U(1)]=\mathbb Z_2$~\cite{Pollmann2010,Chen2011}. In the presence of interactions, the integer classification reduces to $\mathbb Z_8$~\cite{Fidkowski2010,Fidkowski2011,Turner2011}. The value $\omega=2$ remains nontrivial, so the twofold ground-state degeneracy at each boundary survives weak interactions.

These topological statements concern the ground-state manifold, whereas a strong zero mode constrains the entire spectrum and is defined without reference to a topological invariant. The two notions coincide for $\Gamma_2=0$, where the Hamiltonian is quadratic and each Majorana zero mode commutes with $H$ up to corrections exponentially small in $L$. The model then hosts two exact strong zero modes in the same symmetry sector throughout the $\omega=2$ phase. For $\Gamma_2\neq0$, the ground-state degeneracy persists, but the boundary operators are generically only almost conserved at finite energy density and are expected to become almost strong zero modes~\cite{Kemp2017,Else2017,Kemp2020}, an expectation that we qualify for $\mu\neq0$ in Sec.~\ref{sec:obstruction}. Since $\Sigma^y$ commutes with $G$, the corresponding dressed operator is not a strong zero mode of the remaining symmetry in the strict sense. It is the product of the two odd modes and is almost conserved whenever they are, although the converse need not hold.

The antiunitary symmetry also constrains the correlation matrix. A Pauli string is even or odd under $\mathcal T$ according to whether it contains an even or odd number of $Y$ operators. The matrix $K$ in Eq.~\eqref{eq:KM} does not couple strings of opposite parity, so each selected probe carries a definite parity $\epsilon_\alpha=\pm1$, and the correlation matrix satisfies $C_{\alpha\beta}(t)=\epsilon_\alpha\epsilon_\beta C_{\beta\alpha}(t)$. Correlations between probes of equal parity are symmetric, while those between probes of opposite parity are antisymmetric and do not contribute to $C^{\mathrm{s}}(t)$. The symmetrized matrix is therefore block diagonal in the $\mathcal T$ parity, and adding a probe of opposite parity leaves the eigenvalues of a given block unchanged. The convergence test of Sec.~\ref{sec:corrmat} is thus informative only when the added probes share the parity of the retained ones.

\section{Long-lived boundary observables}
\label{sec:results}
We now examine the infinite-temperature boundary correlations of the perturbed dimerized $ZXZ$ chain using exact diagonalization. We consider $L=14$ sites with $\lambda_1=1$, $\lambda_2=0.6$, $\Gamma=\Gamma_2=0.05$, and $\mu=0.1$. In each sector of $G$, we select the $r$ lowest-leakage operators from the two-site boundary basis and follow the eigenvalues of their symmetrized correlation matrix $C^{\mathrm{s}}(t)$.

\subsection{Eigenvalue dynamics}
\label{sec:eigenvalues}
As shown in Fig.~\ref{fig:schematic}(b), the selection step separates two odd operators with $\mu_2=0.013$ and $0.076$ and one even operator with $\mu_2=0.070$ from all remaining ones, which have $\mu_2>1.4$. The two odd operators are orthogonal mixtures of $X_0Z_1$ and $Z_0$, and the even operator is $Y_0Z_1$, in each case with less than $0.2\%$ of the weight on other operators. The diagnostic thus recovers the operators of Eq.~\eqref{eq:Sigma} without assuming them, with $\Sigma^x$ and $\Sigma^z$ mixed because they share a symmetry sector at $\mu\neq0$.

Figure~\ref{fig:present} shows the eigenvalue dynamics for $r=2$ and $r=3$. In the odd sector [Fig.~\ref{fig:present}(a)], the two leading eigenvalues $\Lambda_1(t)$ and $\Lambda_2(t)$ remain close to unity at $\lambda_2t=10^2$ and decay to half of that value near $\lambda_2t\sim10^4$, whereas the third eigenvalue for $r=3$ relaxes by $\lambda_2t\sim10^2$. Two persistent eigenvalues mean two independent long-lived observables, and not a single slow mode detected by both probes. They carry the same $G$ charge and the same $\mathcal T$ parity, so neither symmetry of the model separates them.

In the even sector [Fig.~\ref{fig:present}(b)], only one eigenvalue remains appreciable. At this system size, it decays near $\lambda_2t\sim10^5$, about one order of magnitude later than the odd eigenvalues. We thus resolve two long-lived observables in the odd sector and one in the even sector, consistent with the Majorana picture of Sec.~\ref{sec:model}, in which the even observable is the parity of the boundary fermion formed by the two odd modes. We return to the different lifetimes in Sec.~\ref{sec:obstruction}.

We next test whether the long-lived eigenvalues belong to a fixed set of boundary measurements. The open circles in Fig.~\ref{fig:present} show the eigenvalues of $\widetilde C^{[t_0]}(t)$ for the subspace fixed at $\lambda_2t_0=10^2$, with $m=2$ in the odd sector and $m=1$ in the even sector. They coincide with the instantaneous eigenvalues, as do the results for $r=2$ and $r=3$. For the probe sets shown, however, this agreement is exact by the $\mathcal T$ symmetry of Sec.~\ref{sec:model} and is not a convergence test. In the odd sector, the third probe is $\mathcal T$ odd while the first two are $\mathcal T$ even. In the even sector, the lowest probe is $\mathcal T$ odd while the next two are $\mathcal T$ even. The added probes therefore do not enter the long-lived blocks. 

An informative test adds probes of the same $\mathcal T$ parity. In the odd sector, the fourth lowest-leakage probe is the first such operator. From $t_0$ until $\Lambda_1(t)$ and $\Lambda_2(t)$ have decayed to half of their plateau values, going from $r=2$ to $r=4$ changes them by less than $10^{-3}$. Over the same window, the eigenvalues of $\widetilde C^{[t_0]}(t)$ for $r=4$ and $m=2$ agree with those of $C^{\mathrm{s}}(t)$ to within $10^{-5}$. In the even sector, the only other $\mathcal T$-odd operator in $\mathcal B_2$ is dominated by $Z_0Y_1$ and has the largest second moment of the sector, $\mu_2\approx5.55$. Adding it to the probe set changes the leading eigenvalue $\Lambda_1(t)$ of $C^{\mathrm{s}}(t)$ in this sector by about $10^{-4}$, from $t_0$ until $\Lambda_1(t)$ has decayed to half of its plateau value. 

These results show that the correlation-matrix diagnostic resolves multiple long-lived boundary observables within a single symmetry sector, without constructing the corresponding dressed operators.

\subsection{Second-order perturbative obstruction}
\label{sec:obstruction}
As discussed in Sec.~\ref{sec:model}, topological protection of the ground-state boundary degeneracy does not guarantee strong zero modes throughout the many-body spectrum once interactions are present. A construction of the dressed boundary operators as a power series in $\Gamma$, $\Gamma_2$, and $\mu$, starting from the operators of Eq.~\eqref{eq:Sigma}, makes this concrete. At second order, the perturbation generates a term proportional to $\Gamma_2\mu\,\Sigma^yh$, with $h=Z_0X_1Y_2-Y_2X_3Z_4$, that cannot be removed by further dressing. Since $h$ commutes with $\Sigma^x$, $\Sigma^y$, and $\Sigma^z$, this term commutes with $\Sigma^y$ but not with $\Sigma^x$ or $\Sigma^z$. The dressed operators associated with $\Sigma^x$ and $\Sigma^z$ are therefore obstructed when both $\Gamma_2$ and $\mu$ are nonzero. No such obstruction arises for $\Sigma^y$ at this order, consistent with the longer lifetime of the even-sector observable in Fig.~\ref{fig:present}. The derivation is given in the Appendix.

The obstruction shows that the power series for the two odd operators cannot be continued beyond first order. In this respect they differ from almost strong zero modes in the usual sense, for which the perturbative construction extends to high order and the lifetime is exponentially long in the inverse perturbation strength~\cite{Kemp2017,Else2017,Kemp2020,Yates2020}. This does not prevent long decay times, as we have seen. Indeed, the odd eigenvalues in Fig.~\ref{fig:present}(a) persist more than an order of magnitude beyond the time $\lambda_2t\sim\lambda_2/(\Gamma_2\mu)\sim10^2$ set by the strength of the obstructing term. 

\section{Conclusion and outlook}
\label{sec:conclusion}
We have introduced a boundary diagnostic that identifies multiple independent long-lived observables from a small space of local Hermitian operators. It selects low-leakage boundary probes and analyzes the symmetric part of their full infinite-temperature correlation matrix, whose persistent eigenvalues count these observables and whose eigenvectors give the local measurements that probe them. In a dimerized $ZXZ$ chain with a symmetry-reducing $ZZ$ coupling, we find two long-lived observables that share both the symmetry charge and the $\mathcal T$ parity, together with a longer-lived observable in the even sector. The odd-sector result is stable when the probe set is enlarged within the same symmetry block. A perturbative obstruction at second order, which requires both the interaction and the $ZZ$ coupling, affects the two odd operators but not the even one, consistent with their shorter lifetime. Our approach thus characterizes long-lived boundary dynamics from few-site correlation functions without prior knowledge of the dressed zero-mode operators.

Several limitations and extensions should be noted. The diagnostic detects only observables with appreciable weight in the probe space, so the number of persistent eigenvalues is a lower bound on the number of long-lived modes. Enlarging the support of the boundary-operator basis can improve the overlap with quasilocal modes and reveal additional ones. Persistence over a finite observation window at a fixed system size indicates slow dynamics on the accessible time scales but does not establish exact conservation or the asymptotic scaling of the lifetimes. The same construction applies to other spin chains and symmetry structures, provided that probe sets are compared within the blocks set by all symmetries, including antiunitary ones.

Finally, our approach has a natural connection to operator dynamics in Krylov space~\cite{Parker2019,Yates2020,Yates2020_2,Balasubramanian2022,Rabinovici2025,Nandy2025}. 
The selection step uses only the first Lanczos coefficient of each probe, while the full correlation matrix describes the joint evolution of several initial operators. A block-Lanczos representation~\cite{Craps2025} offers a complementary framework for these dynamics. The long-time accuracy and convergence of truncated block-Lanczos descriptions are the subject of ongoing work~\cite{Na2026}.

\begin{acknowledgments}
This work (I.N., S.M.G.) was primarily supported by the Theory of Materials Program (KC2301) funded by the US Department of Energy, Office of Science, Basic Energy Sciences, Materials Sciences and Engineering Division under Contract No. DE-AC02-05CH11231. Work at the Molecular Foundry was supported by the Office of Science, Office of Basic Energy Sciences, of the US Department of Energy under the same contract No. Computational resources were provided by the National Energy Research Scientific Computing Center (NERSC). J.K. acknowledges support from EPSRC Grant No.~EP/V062654/1. Y.P.
is supported by the US National Science
Foundation (NSF) Grants No. PHY-2216774 and No.
DMR-2406524.
\end{acknowledgments}


\appendix*
\renewcommand{\theequation}{A\arabic{equation}}
\section{Perturbative construction and second-order obstruction}
\label{app:szm}
We examine the perturbative construction of boundary operators that commute with the Hamiltonian in Eq.~\eqref{eq:H}. We write $H=H_0+V$, where $H_0$ contains the two cluster couplings and
\begin{equation}
V=\Gamma\sum_jX_j
+\Gamma_2\sum_jX_jX_{j+1}
+\mu\sum_jZ_jZ_{j+1}.
\label{eq:appV}
\end{equation}
Starting from the boundary operators $\Sigma^\alpha$ of Eq.~\eqref{eq:Sigma}, we seek an expansion
\begin{equation}
\Psi_\alpha
=\Sigma^\alpha+\Psi_\alpha^{(1)}
+\Psi_\alpha^{(2)}+\cdots,
\label{eq:appPsi}
\end{equation}
where $\Psi_\alpha^{(n)}$ is homogeneous of degree $n$ in $\Gamma$, $\Gamma_2$, and $\mu$. Requiring $[H,\Psi_\alpha]=0$ order by order gives
\begin{equation}
[H_0,\Psi_\alpha^{(n)}]
=-[V,\Psi_\alpha^{(n-1)}],
\qquad n\geq1.
\label{eq:appRecursion}
\end{equation}

Let $\mathcal P_0$ denote the orthogonal projection onto the kernel of the unperturbed Liouvillian $\mathcal L_0=[H_0,\,\cdot\,]$ with respect to the Hilbert--Schmidt inner product. Since $\mathcal L_0$ is self-adjoint, its range is the orthogonal complement of its kernel, and Eq.~\eqref{eq:appRecursion} has a solution if and only if
\begin{equation}
\mathcal P_0
[V,\Psi_\alpha^{(n-1)}]=0.
\label{eq:appSolvability}
\end{equation}
The solution is then unique up to an operator in the kernel of $\mathcal L_0$.

At first order, the condition~\eqref{eq:appSolvability} holds for all three seeds. With $d_1=\lambda_1^2-\lambda_2^2$ and $d_2=4\lambda_1^2-\lambda_2^2$, the solutions without a kernel component are
\begin{equation}
\begin{aligned}
\Psi_x^{(1)}
={}&\frac{\Gamma}{\lambda_2}X_0X_1X_2Z_3
-\frac{\mu}{\lambda_1}X_0X_1Z_2\\
&-\frac{\Gamma_2}{d_1}\left(\lambda_1Z_0Z_1Z_2+\lambda_2X_1X_2Z_3\right)\\
&+\frac{\Gamma_2\lambda_1}{d_2}\left(Y_0Z_1Y_2-X_0Y_1Y_2X_3Z_4\right)\\
&+\frac{\Gamma_2}{\lambda_2d_2}\left[(2\lambda_1^2-\lambda_2^2)X_0X_1Z_3-2\lambda_1^2Y_0Y_3Z_4\right],
\end{aligned}
\label{eq:appPsix}
\end{equation}
\begin{equation}
\Psi_z^{(1)}
=\frac{\Gamma}{\lambda_1}X_0X_1Z_2
+\frac{\Gamma_2}{d_1}\left(\lambda_1X_0Z_2+\lambda_2Y_0Y_1X_2Z_3\right),
\label{eq:appPsiz}
\end{equation}
and
\begin{equation}
\begin{aligned}
\Psi_y^{(1)}
={}&-\frac{\Gamma}{\lambda_1}Y_1Z_2
+\frac{\Gamma}{\lambda_2}Y_0X_1X_2Z_3
-\frac{\mu}{\lambda_1}Y_0X_1Z_2\\
&-\frac{\Gamma_2\lambda_1}{d_2}\left(X_0Z_1Y_2+Y_0Y_1Y_2X_3Z_4\right)\\
&+\frac{\Gamma_2}{\lambda_2d_2}\left[(2\lambda_1^2-\lambda_2^2)Y_0X_1Z_3+2\lambda_1^2X_0Y_3Z_4\right].
\end{aligned}
\label{eq:appPsiy}
\end{equation}
These expressions require $\lambda_1\lambda_2d_1d_2\neq0$.

At second order, the condition~\eqref{eq:appSolvability} fails for the two odd seeds. We find
\begin{equation}
\begin{aligned}
\mathcal P_0[V,\Psi_x^{(1)}]
&=-ic\,\Sigma^z h,\\
\mathcal P_0[V,\Psi_z^{(1)}]
&=ic\,\Sigma^x h,\\
\mathcal P_0[V,\Psi_y^{(1)}]
&=0,
\end{aligned}
\label{eq:appObstruction}
\end{equation}
where
\begin{equation}
c=\frac{\Gamma_2\lambda_2\mu}
{\lambda_1^2-\lambda_2^2},
\qquad
h=Z_0X_1Y_2-Y_2X_3Z_4.
\label{eq:apph}
\end{equation}
The operator $h$ satisfies
\begin{equation}
[H_0,h]=0,
\qquad
[h,\Sigma^\alpha]=0,
\quad \alpha=x,y,z.
\label{eq:apphComm}
\end{equation}
The nonzero right-hand sides of Eq.~\eqref{eq:appObstruction} therefore lie in the kernel of $\mathcal L_0$ and cannot be canceled by any choice of $\Psi_\alpha^{(2)}$. For a seed $a\Sigma^x+b\Sigma^z$ with real $a$ and $b$, the projected source is $ic\,(b\Sigma^x-a\Sigma^z)h$, which is nonzero for every such combination, including the mixtures selected by the diagnostic in the main text. For $\Sigma^y$ the second-order equation is solvable when, in addition, $\lambda_1\neq\pm2\lambda_2$ and $2\lambda_1\neq\pm3\lambda_2$. The resulting $\Psi_y^{(2)}$ is lengthy and is not reproduced here.

The origin of Eq.~\eqref{eq:appObstruction} is local. The $XX$ coupling generates the first-order terms $-(c/\mu)\,X_1X_2Z_3$ in $\Psi_x^{(1)}$ and $(c/\mu)\,Y_0Y_1X_2Z_3$ in $\Psi_z^{(1)}$, whose commutators with $\mu Z_2Z_3$ are $-2ic\,X_1Y_2$ and $2ic\,Y_0Y_1Y_2$. Each of these two strings anticommutes with the cluster terms $Z_0X_1Z_2$ and $Z_2X_3Z_4$, which carry the same coupling $\lambda_1$, and commutes with all other terms of $H_0$. Its projection onto the kernel retains the part on which these two cluster terms have opposite signs, which gives $\mathcal P_0(X_1Y_2)=\tfrac{1}{2}\Sigma^zh$ and $\mathcal P_0(Y_0Y_1Y_2)=\tfrac{1}{2}\Sigma^xh$. All other contributions to the second-order sources have vanishing projection.

The obstruction can equivalently be expressed through the second-order effective Hamiltonian. Let $S$ solve $[H_0,S]=V-\mathcal P_0V$, so that $\Psi_\alpha^{(1)}=-[S,\Sigma^\alpha]$, and let $H_{\mathrm{eff}}^{(2)}=\tfrac{1}{2}\mathcal P_0[S,V]$ be the second-order term of the corresponding Schrieffer--Wolff expansion. Since $\mathcal P_0V$ commutes with $\Sigma^\alpha$, the Jacobi identity gives
\begin{equation}
\mathcal P_0[V,\Psi_\alpha^{(1)}]
=[H_{\mathrm{eff}}^{(2)},\Sigma^\alpha].
\label{eq:appIdentity}
\end{equation}
For the present model,
\begin{equation}
H_{\mathrm{eff}}^{(2)}
=\frac{c}{2}\,\Sigma^y h+R,
\qquad
[R,\Sigma^\alpha]=0,
\label{eq:appHeff}
\end{equation}
which reproduces Eq.~\eqref{eq:appObstruction}. The term $\Sigma^yh$ commutes with $\Sigma^y$ but not with $\Sigma^x$ or $\Sigma^z$. It obstructs the perturbative conservation of the two odd boundary operators and produces no obstruction for $\Sigma^y$ at this order.

The freedom to add to $\Psi_\alpha^{(1)}$ an operator $K$ in the kernel of $\mathcal L_0$ does not remove the obstruction. Such an operator changes the projected source by $[\mathcal P_0V,K]$. For $\lambda_1\neq\pm\lambda_2$ the $ZZ$ coupling has no component in the kernel, so $\mathcal P_0V$ contains only terms proportional to $\Gamma$ and $\Gamma_2$. Within the expansion~\eqref{eq:appPsi}, the couplings are independent and $K$ is linear in them, so the terms of order $\Gamma_2\mu$ must cancel separately. Only the part of $K$ proportional to $\mu$, which we write as $\mu C$, contributes at this order. For a seed $a\Sigma^x+b\Sigma^z$, removing the obstruction would therefore require
\begin{equation}
\Gamma_2\mu\,[B,C]=-ic\,(b\Sigma^x-a\Sigma^z)h,
\label{eq:appCancel}
\end{equation}
with $B=\mathcal P_0\sum_jX_jX_{j+1}$. No operator $C$ satisfies this condition for $\lambda_1\neq\pm\lambda_2$. The proof applies to chains of arbitrary length, the only requirement being $L\geq8$.

To show this, we label the eigenstates of $H_0$ by the eigenvalues of its cluster terms $\tau_j=Z_{j-1}X_jZ_{j+1}$, with $j=1,\ldots,L-2$. These terms commute with each other, and their eigenvalues $\pm1$ can be chosen independently. Each of the $2^{L-2}$ assignments is shared by four states, corresponding to the boundary qubits at the two ends of the chain. We call $\tau_j$ excited when its eigenvalue has the sign of its coupling, which is $\lambda_1$ for odd $j$ and $\lambda_2$ for even $j$. Reversing a term that is not excited raises the eigenvalue of $H_0$ by $2|\lambda_1|$ or $2|\lambda_2|$, and reversing an excited term lowers it by the same amount.

Let $Q$ project onto the states in which exactly one of $\tau_1$ and $\tau_3$ is excited and no other term is. There are two such assignments and hence eight states. Since $\tau_1$ and $\tau_3$ both carry the coupling $\lambda_1$, all eight states have the same eigenvalue of $H_0$.

\begin{table}[t]
\caption{Change $\Delta E$ of the eigenvalue of $H_0$ when $X_kX_{k+1}$ acts on a state in the range of $Q$, for $L\geq8$. The last two columns refer to the two assignments in the range of $Q$. Terms $\tau_j$ with $j>L-2$ do not exist and are omitted.}
\label{tab:appBonds}
\begin{ruledtabular}
\begin{tabular}{llcc}
$k$ & Reversed terms & $\tau_1$ excited & $\tau_3$ excited\\
\hline
$0$ & $\tau_1,\tau_2$ & $2|\lambda_2|-2|\lambda_1|$ & $2|\lambda_2|+2|\lambda_1|$\\
$1$ & $\tau_1,\tau_2,\tau_3$ & $2|\lambda_2|$ & $2|\lambda_2|$\\
$2$ & $\tau_1,\ldots,\tau_4$ & $4|\lambda_2|$ & $4|\lambda_2|$\\
$3$ & $\tau_2,\ldots,\tau_5$ & $4|\lambda_2|+4|\lambda_1|$ & $4|\lambda_2|$\\
$4$ & $\tau_3,\ldots,\tau_6$ & $4|\lambda_2|+4|\lambda_1|$ & $4|\lambda_2|$\\
$\geq5$ & $\tau_{k-1},\ldots,\tau_{k+2}$ & $>0$ & $>0$\\
\end{tabular}
\end{ruledtabular}
\end{table}
We first show that the left-hand side of Eq.~\eqref{eq:appCancel} vanishes between these states. Since $X_k$ anticommutes with $\tau_{k-1}$ and $\tau_{k+1}$ and commutes with all other cluster terms, the operator $X_kX_{k+1}$ reverses $\tau_{k-1}$, $\tau_k$, $\tau_{k+1}$, and $\tau_{k+2}$, apart from those that do not exist near the ends of the chain. Table~\ref{tab:appBonds} lists the resulting change of energy for every bond and for both assignments in the range of $Q$. Every bond reverses at least one term with even index, which is never excited. A bond that reverses the excited term also reverses a second term with odd index, which compensates, with the single exception of $X_0X_1$ acting on a state with $\tau_1$ excited. For $k=3$ and $k=4$ the compensating term is $\tau_5$, which exists for $L\geq8$. The energy change is therefore nonzero in all cases for $\lambda_1\neq\pm\lambda_2$. Since $\mathcal P_0$ retains only the matrix elements between states with equal eigenvalues of $H_0$, it follows that $BQ=QB=0$, and hence $Q[B,C]Q=0$ for any operator $C$.

The right-hand side, in contrast, does not vanish between these states. Using $X_2Z_2=-iY_2$, the operator $h$ of Eq.~\eqref{eq:apph} can be written as $h=iX_2(\tau_1-\tau_3)$. In the range of $Q$, the terms $\tau_1$ and $\tau_3$ have opposite eigenvalues, so $\tau_1-\tau_3=\pm2$, and $X_2$ reverses these two terms and no others. The operator $h$ thus moves the excitation between $\tau_1$ and $\tau_3$. It commutes with $Q$ and satisfies $h^2Q=4Q$. The operators $\Sigma^x$ and $\Sigma^z$ commute with $h$ and with every $\tau_j$, and they anticommute with each other, so $(b\Sigma^x-a\Sigma^z)hQ$ squares to $4(a^2+b^2)Q$. Multiplying Eq.~\eqref{eq:appCancel} by $Q$ from both sides therefore gives zero on the left and a nonzero operator on the right, which is a contradiction. The argument does not assume that $C$ is local or that it commutes with $H_0$.

The obstruction is proportional to $\Gamma_2\mu$ and disappears when either coupling vanishes. It does not, however, determine the decay rates of the corresponding boundary correlations. The lifetimes observed in the interacting model must be characterized dynamically, as discussed in Sec.~\ref{sec:obstruction}.


\bibliography{manuscript}  

\end{document}